\documentclass[aps,pra,twocolumn,amsmath,amssymb]{revtex4-2}
\usepackage[colorlinks,pdfusetitle,urlcolor=blue,citecolor=blue,linkcolor=blue,bookmarksnumbered,plainpages=false]{hyperref}

\renewcommand{\vec}{\mathbf}
\newcommand{\probeE}{\vec{E}_0}
\newcommand{\probeB}{\vec{B}_0}
\newcommand{\G}{\mathbb{G}^{(1)}}

\newcommand{\var}{X}

\newcommand{\mParallel}{m_\parallel}
\newcommand{\mPerp}{m_\perp}
\newcommand{\rSq}{w}
\usepackage{graphicx}
\usepackage{bm}
\usepackage{siunitx}

\renewcommand{\ang}{\psi}

\usepackage{tikz}
\usetikzlibrary{calc}
\usetikzlibrary{patterns}
\usepackage{booktabs}
\begin{document}

\title{The Scharnhorst Effect Beyond Perfect Reflectors}
\author{Robert Bennett}
\affiliation{School of Physics \& Astronomy, University of Glasgow, Glasgow G12 8QQ, United Kingdom}
\date{\today}

\begin{abstract} 
The Scharnhorst effect is a prediction of low-frequency effective quantum electrodynamics (QED) whereby material boundaries modify quantum vacuum fluctuations such that the refractive index of the intervening vacuum falls slightly below unity, corresponding to a phase velocity slightly above $c$. Previous calculations of the effect have largely been restricted to perfectly reflecting boundaries. Here we develop a general formulation in terms of the electromagnetic dyadic Green's tensor, allowing for arbitrary geometries and frequency-dependent material response functions. We recover known results for perfect reflectors and show that imperfect reflection can, perhaps counter-intuitively, increase the magnitude of the refractive-index shift. In particular, we show that a single imperfectly reflecting plate can induce a non-zero, albeit subluminal, shift that vanishes in the perfect-reflector limit. For parallel plates made of dispersive and dissipative materials, we find that both the sign and magnitude of the shift depend sensitively on the material response and plate separation. We identify constraints on the material properties required to support a prediction of superluminal phase propagation, even within the low-frequency approximation.
\end{abstract}
\maketitle

The Scharnhorst effect \cite{scharnhorstPropagationLightVacuum1990,*scharnhorstCorrigendumPropagationLight2018,bartonFasterthancLightParallel1990} predicts that light propagating normal to two parallel, perfectly conducting plates has phase and group velocities slightly exceeding the unbounded-vacuum value $c$. The prediction is derived in a low-frequency approximation, valid for photon energies much smaller than the electron rest energy. A sharp signal front contains arbitrarily high frequencies, so the approximation cannot determine the wavefront velocity. This was considered in detail by Ben-Menahem \cite{ben-menahemCausalityConductingPlates1990}, who argued that resolving an advance before reflections from the plates become important would require a sufficiently sharp front to introduce frequency components outside the low-frequency regime. The same work developed a causal-diagram argument that, at two-loop order, the wavefront continues to propagate at exactly $c$. At a similar time, Milonni and Svozil \cite{milonniImpossibilityMeasuringFasterthanc1990} argued that the uncertainty associated with a finite signal switch-on time overwhelms the predicted advance, preventing its resolution in a measurement of signal velocity. 

The interpretation of the effect at high frequencies has nevertheless been debated. Combining the low-frequency result with the Kramers--Kronig dispersion relation, Barton and Scharnhorst \cite{bartonQEDParallelMirrors1993} argued that, under the assumptions of their analysis, either the wavefront velocity exceeds $c$, or the modified vacuum responds as an amplifying medium over some frequency range. Liberati, Sonego, and Visser \cite{liberatiFasterthancSignalsSpecial2002} subsequently examined the consequences of possible superluminal signal propagation in this setting, showing that the effective geometry associated with a single pair of plates is stably causal and hence admits no closed causal curves.

Despite its extremely small magnitude, the effect raises a fundamental question: how do boundaries alter the propagation of light through otherwise empty space? Subsequent work has placed this question in a broader context. Studies of modified vacua have related velocity shifts to vacuum energy and stress, and developed effective-action descriptions of photon propagation \cite{giesLightPropagationNontrivial1998,dittrichLightPropagationNontrivial1998,latorreSpeedLightNontrivial1995}. For confined vacua, an electric-conductor/magnetic-conductor plate pair was found to reverse the sign of the original effect, producing a subluminal velocity \cite{cougo-pintoSpeedLightConfined1999}, while extensions to more general nonlinear electromagnetic Lagrangians were considered in \cite{baroneScharnhorstEffectGeneral2005}. Other studies established the angular dependence and absence of birefringence between ideal conducting plates \cite{liberatiScharnhorstEffectOblique2001a}, and investigated rectangular waveguides \cite{rodriguesPhysicalMeasurableVacuum2004}. Very recently, a phonon analogue of the Scharnhorst effect has been proposed \cite{beenakkerPhononScharnhorstEffect2026}, alongside a theoretical proposal for a route to observation of the effect using squeezed light \cite{anisimovObservationScharnhorstEffect2026}. 

This work focuses on the low-frequency refractive-index correction, leaving aside implications for signal propagation. By formulating the low-frequency velocity shift in terms of vacuum field correlations expressed through the electromagnetic dyadic Green's tensor, we will demonstrate that \emph{even within the restricted regime of low-frequency QED}, the prediction of a superluminal phase velocity is subject to stringent constraints upon material properties. On the way, we will present formulae from which one can analytically recover the known results for ideal electric and magnetic reflectors (as well as vacuum index-matched media) at arbitrary propagation angles \cite{cougo-pintoSpeedLightConfined1999,liberatiScharnhorstEffectOblique2001a}. From the same formulae, we will also obtain analytic closed-form results for propagation near a single imperfect reflector, which we will show induces a non-zero (albeit subluminal) shift as compared to the corresponding perfect reflector for which the shift vanishes. We will also numerically evaluate our formulae for parallel plates made up of realistic materials, in which the constraints on material properties become clear. Although our explicit applications in this work concern planar interfaces, the formulation also provides a direct route to non-planar geometries.

The structure of the work is as follows. We will begin in Section \ref{refractiveIndexShiftSection} by recapitulating Barton's derivation of the effect from the Euler-Heisenberg Lagrangian. We will then reformulate this by writing the resulting vacuum field correlation functions in terms of the dyadic Green's tensor, and demonstrate how we can take advantage of electromagnetic duality symmetry to simplify calculations. In Section \ref{planarSystemsSec} we consider vacuum correlation functions for general planar systems, before investigating velocity shifts near several classes of materials in Section \ref{specificMatsSection}.

\section{Derivation of the velocity shift in terms of correlation functions}\label{refractiveIndexShiftSection}

In this section we will closely follow the derivation presented by Barton in \cite{bartonFasterthancLightParallel1990}, deriving the leading correction to the vacuum phase index by linearising the Euler–Heisenberg equations in a weak probe field. We begin with the Euler-Heisenberg Lagrangian in a system of natural units where $\hbar = c = \varepsilon_0 = \mu_0=1$
\begin{equation}\label{EH_Lagrangian}
\mathcal{L} = \frac{1}{2} (\vec{E}^2 - \vec{B}^2) + g \left[ (\vec{E}^2 -\vec{B}^2)^2 + 7 (\vec{E} \cdot \vec{B})^2 \right]
\end{equation}
where $\vec{E}$ and $\vec{B}$ are quantised electric and magnetic fields, and $g = {2\alpha^2}/(45m^4)$ with $\alpha$ the fine structure constant and $m$ the mass of the electron. The first term of $\mathcal{L}$ is quadratic in the fields, meaning that the variation of that part of the Lagrangian produces a set of linear equations of motion --- the ordinary Maxwell equations. The second term is quartic in the fields thereby producing non-linear equations of motion, and is the origin of the field-dependent effective refractive index that underpins the Scharnhorst mechanism.

We will derive the relevant equations of motion by variation of the Lagrangian $\mathcal{L}$ with respect to the vector potential $\vec{A}$ in Coulomb gauge 
\begin{equation}
\vec{E} = -\dot{\vec{A}}-\nabla \phi  \qquad \vec{B} = \nabla \times \vec{A},
\end{equation}
where $\phi$ is the scalar potential. The Euler-Lagrange equations for the vector potential are
\begin{equation}\label{EL_General}
\frac{\partial{\mathcal{L}}}{\partial A_i} - \frac{d}{dt}\frac{\partial{\mathcal{L}}}{\partial \dot{A}_i} - \partial_j \frac{\partial{\mathcal{L}}}{\partial (\partial_j A_i)} =0,
\end{equation} 
which are most easily simplified by noting that
\begin{equation}
\frac{\partial \mathcal{L}}{\partial \dot{A}_i} = \frac{\partial \mathcal{L}}{\partial {E}_j} \frac{\partial {E}_j}{\partial \dot{A}_i}  = -\frac{\partial \mathcal{L}}{\partial {E}_j} \delta_{ij} = -\frac{\partial \mathcal{L}}{\partial {E}_i},
\end{equation}
and similarly
\begin{equation}
\frac{\partial \mathcal{L}}{\partial (\partial_j {A}_i)} = \frac{\partial \mathcal{L}}{\partial {B}_k} \frac{\partial {B}_k}{\partial (\partial_j {A}_i)}  =\frac{\partial \mathcal{L}}{\partial {B}_k} \varepsilon_{klm} \delta_{lj} \delta_{mi}=- \varepsilon_{ijk} \frac{\partial \mathcal{L}}{\partial {B}_k}.
\end{equation}
The dependence of $\mathcal{L}$ upon $\vec{A}$ is entirely via derivatives, so the first term of Eq.~\eqref{EL_General} vanishes and the remainder reduces to:
\begin{equation}
\frac{d}{dt}\frac{\partial \mathcal{L}}{\partial \vec{E}} + \nabla \times  \frac{\partial \mathcal{L}}{\partial \vec{B}} = 0 
\end{equation}
from which one derives:
\begin{align}
&\dot{\vec{E}} - \nabla \times \vec{B}\notag \\
&+\frac{d}{dt}\left[4g(\vec{E}^2 -\vec{B}^2)\vec{E}   + 14 g(\vec{E}\cdot \vec{B})\vec{B}\right] \notag\\
&\qquad + \nabla \times  \left[-4g(\vec{E}^2 -\vec{B}^2)  \vec{B} + 14 g(\vec{E}\cdot \vec{B})\vec{E} \right] = 0 
\end{align}
where the terms independent of $g$ have been isolated. In the limit $g \to 0$, the above is Ampere's circuital law in vacuum and in the absence of free currents. The terms proportional to $g$ can be interpreted by reference to the same law but in a medium (also without free currents), which reads:
\begin{equation}\label{AmpereInMedium}
\nabla \times \vec{H} = \dot{\vec{D}}
\end{equation}
where $\vec{D} = \vec{E} + \vec{P}$ and $\vec{H}= \vec{B} - \vec{M}$, with $\vec{P}$ and $\vec{M}$ the polarisation and magnetisation of the medium, respectively. Inserting these into Eq.~\eqref{AmpereInMedium} and rearranging, one has:
\begin{equation}
 \vec{\dot{E}} - \nabla \times \vec{B} + \vec{\dot{P}}  +\nabla \times  \vec{M}  = 0
\end{equation}
allowing for the identification of
\begin{align}
\vec{P} &= 4g(\vec{E}^2 -\vec{B}^2)\vec{E}   + 14 g(\vec{E}\cdot \vec{B})\vec{B}\\
\vec{M} &= -4g(\vec{E}^2 -\vec{B}^2)  \vec{B} + 14 g(\vec{E}\cdot \vec{B})\vec{E} 
\end{align}
Now we let the fields become:
\begin{equation}
\vec{E} \to \vec{E} + \probeE, \quad\qquad \vec{B} \to \vec{B} + \probeB
\end{equation}
where $\probeE$ and $\probeB$ are weak, classical, `probe' electric and magnetic fields. We linearise $\vec{P}$ and $\vec{M}$ by keeping only terms that are proportional to $\probeE$ and $\probeB$, and further drop terms proportional to $\probeB$ from $\vec{P}$  and $\probeE$ from $\vec{M}$ as these will vanish when vacuum expectation values are taken in a subsequent step. Retaining only terms from $\vec{P}$ that are linear in $\probeE$ and terms from $\vec{M}$ that are linear in $\probeB$, one finds
\begin{align*}
\vec{P} &\to 4g (\vec{E}^2-\vec{B}^2)\probeE + 8g (\vec{E} \cdot \probeE)\vec{E} + 14g (\probeE \cdot \vec{B})\vec{B}\\
\vec{M} &\to -4g (\vec{E}^2-\vec{B}^2)\probeB + 8g (\vec{B} \cdot \probeB)\vec{B} + 14g (\probeB \cdot \vec{E})\vec{E}
\end{align*}
the second of which can be arrived at very easily from the first by noting that $\vec{P}$ and $\vec{M}$ differ only by an interchange of $\vec{E}$ and $\vec{B}$. Proceeding, we take vacuum expectation values and identify
\begin{equation}
P_i = \chi^E_{ij} E_{0,j} \qquad \qquad M_i = \chi^M_{ij} B_{0,j}
\end{equation}
The corresponding permittivity and permeability tensors (denoted with a superscript V for vacuum, to distinguish them from permittivities and permeabilities later introduced for the surface itself) then read, to linear order in $g$ \footnote{For the permeability the exact relation is $(\mu^\mathrm{V}_{ij})^{-1} = \delta_{ij} -  \chi^M_{ij} $, meaning that $\mu^\mathrm{V}_{ij}= \delta_{ij} + \chi^M_{ij} + \mathcal{O}(g^2)$}
\begin{align}
\varepsilon^\mathrm{V}_{ij} &= \delta_{ij} +  \chi^E_{ij}  =  \delta_{ij} +\Delta \varepsilon^\mathrm{V}_{ij}\\
\mu^\mathrm{V}_{ij} &= \delta_{ij} +  \chi^M_{ij}  =  \delta_{ij} +\Delta \mu^\mathrm{V}_{ij}
\end{align}
with
\begin{align}
\Delta \varepsilon^\mathrm{V}_{ij} &=\langle 4g\delta_{ij} (\vec{E}^2-\vec{B}^2) + 8g E_i E_j + 14g B_i B_j\rangle \\
\Delta \mu^\mathrm{V}_{ij} &=\langle-4g\delta_{ij} (\vec{E}^2-\vec{B}^2)+ 8g B_i B_j + 14g E_i E_j \rangle 
\end{align}
showing that the field-dependent refractive index can be deduced by knowledge of equal-point electric and magnetic field correlation functions. These, of course, diverge in free space, but a finite shift due to an environment can be isolated. Macroscopic QED provides a convenient way of calculating such renormalised shifts in arbitrary environments
\begin{align}
\langle E_i(\vec{r}) E_j (\vec{r}')\rangle_\text{ren.}&= -\frac{1}{\pi} \int_0^\infty \mathrm{d} \xi \, \xi^2 \G_{ij}(\vec{r},\vec{r}',i\xi)\notag\\
&\equiv \mathcal{E}_{ij}(\vec{r},\vec{r}') \label{ECorr}\\
\langle B_i(\vec{r}) B_j (\vec{r}')\rangle_\text{ren.} &= -\frac{1}{\pi} \int_0^\infty \mathrm{d} \xi \, [\nabla \times \G(\vec{r},\vec{r}',i\xi) \times \overleftarrow{\nabla}']_{ij}\notag\\
& \equiv\mathcal{B}_{ij}(\vec{r},\vec{r}') \label{BCorr} 
\end{align}
where $\G(\vec{r},\vec{r}',\omega)$ is the scattering dyadic Green's tensor of the environment at hand, for source position $\vec{r}'$, observation position $\vec{r}$ and frequency $\omega$ --- Eqs \eqref{ECorr} and \eqref{BCorr} have already been Wick-rotated to imaginary frequency $i\xi$. Note that for the reciprocal, time-reversal-invariant equilibrium systems considered here $\langle E_i(\vec{r}) B_j (\vec{r}')\rangle_\text{ren.}=0$, which means that if we had kept terms from $\vec{P}$ linear in $\probeB$ and terms from $\vec{M}$ linear in $\probeE$, these would have vanished at this stage. 

 In terms of the correlation functions \eqref{ECorr} and \eqref{BCorr}, the permittivity and permeability tensors are:
\begin{align}
\Delta \varepsilon^\mathrm{V}_{ij} &= 4g \delta_{ij}\text{Tr}(\mathcal{E} - \mathcal{B}) + 8g \mathcal{E}_{ij} + 14g \mathcal{B}_{ij}  \label{permittivityInTermsOfCorrelators}\\
\Delta \mu^\mathrm{V}_{ij} &=-4g\delta_{ij} \text{Tr}(\mathcal{E} - \mathcal{B}) + 8g \mathcal{B}_{ij} + 14g \mathcal{E}_{ij}  \label{permeabilityInTermsOfCorrelators}
\end{align}
where $\mathcal{E} \equiv \mathcal{E} (\vec{r},\vec{r}) $ and $\mathcal{B} \equiv \mathcal{B} (\vec{r},\vec{r})$. 

In practice, only the matrix $\mathcal{E}$ needs to be calculated in order to obtain the permittivity and permeability tensors --- $\mathcal{B}$ can be obtained from \eqref{ECorr} by an appropriate duality transformation, namely:
\begin{equation}\label{dualityTransformation}
 \nabla \times \G(\vec{r},\vec{r}',i\xi) \times \overleftarrow{\nabla}' = [\xi^2 \G(\vec{r},\vec{r}',i\xi)]_{\varepsilon \leftrightarrow \mu}
\end{equation}
(see, e.g., \cite{buhmann2012Book1}, Eq.~B.155). This will hold as long as the observation point $\vec{r}$ is in vacuum, as will always be the case in this work. This means we can obtain $\mathcal{B}$ directly from results for $\mathcal{E}$ simply by swapping $\varepsilon$ and $\mu$. 

For a wave propagating in direction $\hat{\vec{k}}$ with transverse electric polarisation vector $\vec{e}$ and transverse magnetic polarisation vector $\hat{\vec{b}} = \hat{\vec{k}} \times \hat{\vec{e}}$, the refractive index $n$ of vacuum becomes
\begin{align}
n^2 &= 1 + \vec{e}\cdot \bm{\Delta \varepsilon}^\mathrm{V}  \cdot \vec{e} +\vec{b}\cdot \bm{\Delta \mu}^\mathrm{V} \cdot \vec{b} \notag \\
&=  (1+\Delta n )^2 \approx 1 + 2\Delta n 
\end{align}
thus yielding the final expression for the refractive index shift for the permittivity and permeability tensors \eqref{permittivityInTermsOfCorrelators} and \eqref{permeabilityInTermsOfCorrelators} as
\begin{equation}\label{originalDeltan}
\Delta n = \frac{1}{2}\left( \vec{e}\cdot \bm{\Delta \varepsilon}^\mathrm{V} \cdot \vec{e} +\vec{b}\cdot \bm{\Delta \mu}^\mathrm{V} \cdot \vec{b}  \right).
\end{equation}
A negative $\Delta n$ therefore corresponds to a local phase velocity greater than $c$.

\section{General planar systems}\label{planarSystemsSec}
\subsection{Simplification of $\Delta n$}

Equation \eqref{originalDeltan} gives the refractive-index shift in terms of the local electromagnetic response tensors. We now specialise to systems that are translationally invariant in the $xy$ plane and rotationally invariant about the $z$ axis. For the isotropic materials considered here, these assumptions ensure that the correlation tensors are diagonal, with equal $xx$ and $yy$ components. Without loss of generality, we choose the plane of incidence to be the $xz$ plane, so that
\begin{equation}
\hat{\vec{k}}_\text{probe}= (\sin \theta, 0, \cos \theta)
\end{equation}
In this case a natural choice of basis for the two possible polarisations is that of transverse electric ($s$) and transverse magnetic ($p$) waves, with unit polarisation vectors
\begin{align*}
\vec{e}_s &= (0,1,0), & \vec{b}_s &= (-\cos \theta, 0, \sin \theta),\\
\vec{e}_p &= (-\cos \theta, 0, \sin \theta), & \vec{b}_p &= (0,-1,0),
\end{align*}
giving
\begin{align}
\Delta n_s &= \frac{1}{2}\left( \Delta \varepsilon^\mathrm{V}_{yy} +\cos^2\theta \Delta \mu^\mathrm{V}_{xx} + \sin^2\theta \Delta \mu^\mathrm{V}_{zz}  \right)\\
\Delta n_p &= \frac{1}{2}\left( \cos^2 \theta \Delta \varepsilon^\mathrm{V}_{xx} + \sin^2 \theta \Delta \varepsilon^\mathrm{V}_{zz}  + \Delta \mu^\mathrm{V}_{yy}  \right)
\end{align}
Or, more explicitly, 
\begin{align}
&\Delta n_s = \frac{1}{2} g \big[(4 \mathcal{B}_{xx}-4 \mathcal{B}_{zz}+7 \mathcal{E}_{xx}-7 \mathcal{E}_{zz})\cos (2 \theta ) \notag \\
&+4 \mathcal{B}_{xx}+14 \mathcal{B}_{yy}+4 \mathcal{B}_{zz}+7 \mathcal{E}_{xx}+8 \mathcal{E}_{yy}+7 \mathcal{E}_{zz}\big]\label{indexShiftViaCorrelatorTE}\\
&\Delta n_p =  \frac{1}{2} g \big[ (7 \mathcal{B}_{xx}-7 \mathcal{B}_{zz}+4 \mathcal{E}_{xx}-4 \mathcal{E}_{zz})\cos (2 \theta )\notag \\
&+7 \mathcal{B}_{xx}+8 \mathcal{B}_{yy}+7 \mathcal{B}_{zz}+4 \mathcal{E}_{xx}+14 \mathcal{E}_{yy}+4 \mathcal{E}_{zz}\big]\label{indexShiftViaCorrelatorTM}
\end{align}

Equations \eqref{indexShiftViaCorrelatorTE} and \eqref{indexShiftViaCorrelatorTM} reduce calculation of the refractive index shift at arbitrary angles of incidence to that of electric and magnetic correlation functions. The dependence on geometry and materials enters entirely through the scattering Green's tensor $\G$ appearing in Eqs \eqref{ECorr} and \eqref{BCorr}, for which we now make a choice.

\subsection{Planar correlation functions}
\begin{figure}[h!]

\begin{tikzpicture}[thick, >=stealth]

\def\d{4}
\def\h{4}
\def\t{1.5}
\def\extra{0.5}

\def\th{35}
\def\r{0.65}

\fill[lightgray] (-\t,0) rectangle (0,\h);
\fill[lightgray] (\d,0) rectangle (\d+\t,\h);

\def\hatchwidth{0.2}

\pattern[pattern=north east lines, pattern color=black!50]
    (-\hatchwidth,0) rectangle (0,\h);

\pattern[pattern=north east lines, pattern color=black!50]
    (\d,0) rectangle ({\d+\hatchwidth},\h);
\draw (0,0) -- (0,\h);
\draw (\d,0) -- (\d,\h);

\draw[->] (-\t-\extra,0.5*\h) --
    (\d+\t+\extra,0.5*\h)
    node[anchor=west] {$z$};

\draw[->] (0,-\extra)node[anchor=north] {$0$} -- (0,\h+\extra)
    node[anchor=south] {$x$};

\draw[dashed,thin] (\d,-\extra) node[anchor=north] {$d$}
    -- (\d,\h+\extra);

\node at (-0.5*\t,0.92*\h) {$\varepsilon^-,\mu^-$};
\node at (\d+0.5*\t,0.92*\h) {$\varepsilon^+,\mu^+$};

\coordinate (A) at (1,0.5*\h);

\path (A) ++({\th+180}:0.8) coordinate (Kstart);
\path (A) ++(\th:2.8) coordinate (Kend);

\draw[->] (Kstart) -- (Kend)
    node[pos=0.8,above left] {$\vec{k}_\text{probe}$};

\draw[->] (A) ++(\r,0)
    arc[start angle=0,end angle=\th,radius=\r];

\node at ({1+0.9*cos(\th/2)},
         {0.5*\h+0.9*sin(\th/2)}) {$\theta$};

\end{tikzpicture}

\caption{Geometry considered in this work. Two magnetodielectric parallel plates of permittivities $\varepsilon^\pm$ and permeabilities $\mu^\pm$ are separated by a vacuum gap of width $d$, and an electromagnetic wave propagates at an angle $\theta$ relative to the surface normal. }\label{geomFig}
\end{figure}
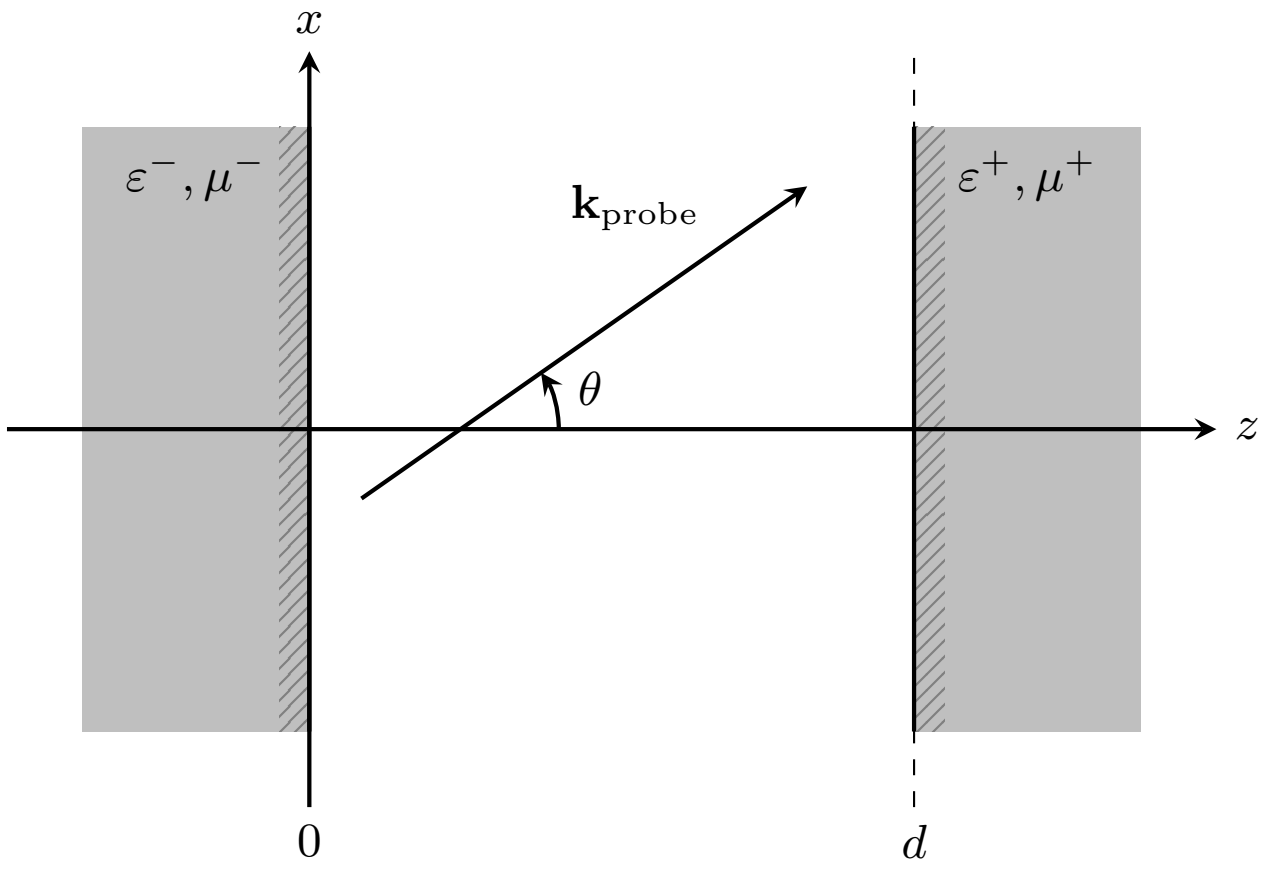

Equations \eqref{indexShiftViaCorrelatorTE} and \eqref{indexShiftViaCorrelatorTM} are valid in any system with diagonal correlation functions in the Cartesian basis -- this includes planar layered systems.  We consider two homogeneous, isotropic magnetodielectric half-spaces separated by a vacuum gap of width $d$, as illustrated in Fig.~\ref{geomFig}.
The half-space $z<0$ has permittivity $\varepsilon^-$ and permeability $\mu^-$, while the half-space $z>d$ has permittivity $\varepsilon^+$ and permeability $\mu^+$. All four material response functions may depend on frequency. For source and observation points within the vacuum gap, the scattering Green’s tensor is given by \cite{buhmann2012Book1}:
\begin{align}\label{GStart}
&\G(\vec{r},\vec{r}',\omega) = \frac{i}{8\pi^2} \int \mathrm{d}^2 k_\parallel \frac{e^{i \vec{k}_\parallel \cdot (\vec{r}-\vec{r}')}}{k_z} \notag \\
&\times\sum_{\sigma = s,p}\frac{1}{D_\sigma} \Bigg\{ R_\sigma^+R_\sigma^-e^{2ik_z d}\bigg[\vec{e}_\sigma^+ \otimes \vec{e}_\sigma^+ e^{i k_z (z-z')}\notag \\
&+\vec{e}_\sigma^- \otimes \vec{e}_\sigma^- e^{-i k_z (z-z')}\bigg]\notag+\vec{e}_\sigma^+ \otimes \vec{e}_\sigma^- R_\sigma^- e^{ik_z (z+z') }\\
&\qquad\qquad\qquad\qquad + \vec{e}_\sigma^- \otimes \vec{e}_\sigma^+R_\sigma^+ e^{ik_z(2d - z - z')} \Bigg\}
\end{align}
where $\vec{k}_\parallel =(k_x, k_y,0)$, $k_\parallel = |\vec{k}_\parallel|$, $k_z = \sqrt{\omega^2 - k_\parallel^2}$, and the polarisation vectors are
\begin{align}
\vec{e}_s^\pm &= \vec{e}_{k_\parallel} \times \vec{e}_z & \vec{e}_p^\pm = \frac{1}{k} (k_\parallel \vec{e}_z \mp k_z \vec{e}_{k_\parallel})
\end{align}
with $k=\omega$ (in natural units and in vacuum) $\vec{e}_z = (0,0,1)$, and  $\vec{e}_{k_\parallel} = \frac{1}{k_\parallel} (k_x, k_y, 0)$. The multi-reflection denominator is:
\begin{equation}
 D_\sigma = 1 - R_\sigma^- R_\sigma^+ e^{2i k_z d} 
\end{equation}
and the explicit forms of the reflection coefficients are:
\begin{align}\label{basicReflectionCoeffs}
R_s^\pm &= \frac{\mu^\pm k_z - k_z^\pm}{\mu^\pm k_z + k_z^\pm} & R_p^\pm &= \frac{\varepsilon^\pm k_z - k_z^\pm}{\varepsilon^\pm k_z + k_z^\pm} 
\end{align}
with $k_z^\pm = \sqrt{\varepsilon^\pm \mu^\pm \omega^2 - k_\parallel^2}$. From Eq.~\eqref{basicReflectionCoeffs} one can see that $R_s^\pm$ and $R_p^\pm$ are related by swapping $\varepsilon^\pm \leftrightarrow \mu^\pm$, so a duality transformation can be enforced on quantities stemming from them by swapping $s\leftrightarrow p$.

Taking the coincidence limit $\vec{r}=\vec{r}'$ in Eq.~\eqref{GStart}, we introduce polar coordinates $k_x = k_\parallel \cos \phi$ and $k_y = k_\parallel \sin \phi$. The angular integral over $\phi$ becomes trivial and causes all off-diagonal elements of $\G$ to vanish. Evaluating the resulting expression at imaginary frequency $\omega = i \xi$, we introduce another set of polar coordinates $k_\parallel = \var \cos \ang$ and $\xi = \var \sin \ang$, and after substituting the result into \eqref{ECorr} one is left with
\begin{align}
\mathcal{E} &=\frac{1}{8\pi^2} \int_0^\infty \mathrm{d} \var \, \var^3 \int_0^{\pi/2} \mathrm{d} \ang {\cos\ang}{}\notag \\
&\times\Big[
(F_p^- - \sin^2\ang\,F_s^+) \mParallel + 2\cos^2\ang\,F_p^+ \mPerp \Big]\label{generalECorr} \\
\mathcal{B} &=\frac{1}{8\pi^2} \int_0^\infty \mathrm{d} \var \, \var^3 \int_0^{\pi/2} \mathrm{d} \ang {\cos\ang}{}\notag \\
&\times\Big[
(F_s^- - \sin^2\ang\,F_p^+) \mParallel + 2\cos^2\ang\,F_s^+ \mPerp \Big]\label{generalBCorr}
\end{align}
where
\begin{align}
\mParallel  &= \text{diag}(1,1,0) & \mPerp &=  \text{diag}(0,0,1)
\end{align}
and
\begin{equation}\label{generalFDef}
F_\sigma^\pm =
\frac{
R_\sigma^- e^{-2\var z}
+ R_\sigma^+ e^{-2\var (d-z)}
\pm 2R_\sigma^-R_\sigma^+ e^{-2\var d}
}{
1-R_\sigma^-R_\sigma^+ e^{-2 \var d}
}
\end{equation}
with
\begin{align}
R_s^\pm(\var,\ang)&=
\frac{\mu^\pm(i\var\sin\ang)-q_\pm}
     {\mu^\pm(i\var\sin\ang)+q_\pm}\label{generalRs}\\
R_p^\pm(\var,\ang)&=
\frac{\varepsilon^\pm(i\var\sin\ang)-q_\pm}
     {\varepsilon^\pm(i\var\sin\ang)+q_\pm} \label{generalRp}
\end{align}
where 
\begin{equation}
q_\pm=
\sqrt{\cos^2\ang+
\varepsilon^\pm(i\var \sin \ang)\mu^\pm(i\var \sin \ang) \sin^2\ang}.
\end{equation}

Since the material dependence of Eq.~\eqref{generalECorr} enters entirely through the reflection coefficients, Eq.~\eqref{generalBCorr} follows from Eq.~\eqref{generalECorr} by interchanging $s$ and $p$, in accordance with the duality transformation \eqref{dualityTransformation}. For general frequency-dependent $\varepsilon^\pm$ and $\mu^\pm$, the integrals in \eqref{generalECorr} and \eqref{generalBCorr} require numerical evaluation. We therefore begin by considering several simplifying cases that admit analytical treatment.

\section{Specific geometries and materials}\label{specificMatsSection}
\subsection{Cavity with constant reflection coefficients}\label{constReflSection}

We begin with the case of constant reflection coefficients, $R_\sigma^\pm(X,\psi)=r_\sigma^\pm$, for which Eqs \eqref{generalECorr} and \eqref{generalBCorr} can be evaluated analytically. The angular integrations are elementary and yield:
\begin{align}
\mathcal{E} &= \left(M_p^- - \frac{M_s^+}{3}\right)\mParallel + \frac{4}{3}M_p^+ \mPerp \\
\mathcal{B} &= \left(M_s^- - \frac{M_p^+}{3}\right)\mParallel+ \frac{4}{3}M_s^+ \mPerp
\end{align}
where
\begin{align}
M_\sigma^\pm = &\frac{1}{8\pi^2} \int_0^\infty \mathrm{d} \var  \var^3 \notag \\
&\times \frac{
r_\sigma^- e^{-2\var z}
+ r_\sigma^+ e^{-2\var (d-z)}
\pm 2r_\sigma^-r_\sigma^+ e^{-2\var d}
}{
1-r_\sigma^-r_\sigma^+ e^{-2 \var d}
}
\end{align}
The integral can be carried out by expanding the multiple-reflection denominator as a geometric series and integrating term-by-term, resulting in
\begin{align*}
M_\sigma^\pm&=\frac{1}{8\pi^2}  \frac{3}{8 d^4} \bigg[r_\sigma^- \Phi \left(r_\sigma^- r_\sigma^+ ,4,\frac{z}{d}\right)+r_\sigma^+ \Phi \left(r_\sigma^- r_\sigma^+,4,1-\frac{z}{d}\right)\\
&\qquad \qquad \pm 2 \text{Li}_4(r_\sigma^- r_\sigma^+)\bigg]
\end{align*}
where $\Phi(x,s,a)$ is the Lerch transcendent and $\text{Li}_s$ is the polylogarithm. Using the above in Eq.~\eqref{indexShiftViaCorrelatorTE}, one finds
\begin{align}
\Delta n_s&=\frac{g}{128 \pi ^2 d^4} \Bigg\{ 11\big(5-\cos (2 \theta )\big)\notag \\
&\times  \bigg[ r_s^+ \Phi \left(r_s^-r_s^+,4,1-\frac{z}{d}\right)+ r_s^-\Phi \left(r_s^-r_s^+,4,\frac{z}{d}\right)\notag \\
&+ r_p^+\Phi \left(r_p^-r_p^+,4,1-\frac{z}{d}\right)+ r_p^- \Phi \left(r_p^-r_p^+,4,\frac{z}{d}\right)\bigg]\notag\\
&-2 (35 \cos (2 \theta )+53) \text{Li}_4(r_s^-r_s^+)\notag\\
&-2 (53 \cos (2 \theta )+35) \text{Li}_4(r_p^-r_p^+)\Bigg\}\label{nsConstantR}
\end{align}
with $\Delta n_p$ being obtained by interchanging $p\leftrightarrow s$.

Constant reflection coefficients arise in several limiting cases of interest. The most familiar are perfect electric conductors (PECs), obtained in the limit $\varepsilon\to\infty$ at fixed finite $\mu$, and perfect magnetic conductors (PMCs), obtained in the limit $\mu\to\infty$ at fixed finite $\varepsilon$. The corresponding reflection coefficients are
\begin{align}
&\text{PEC:} &r_s^\pm &= -1 & r_p^\pm &= 1 \label{PEC_R}\\
&\text{PMC:} &r_s^\pm &= 1 & r_p^\pm &= -1 \label{PMC_R}\
\end{align}
A second, largely theoretical, example is provided by non-dispersive media whose refractive indices are matched to that of vacuum, $\varepsilon \mu = 1$, although the individual permittivities and permeabilities may differ from unity. In this case the reflection coefficients become independent of both $X$ and $\psi$, reducing to
\begin{align}
 r_s^\pm &= \frac{1-\varepsilon^\pm}{ 1+\varepsilon^\pm} & r_p^\pm &=- \frac{1-\varepsilon^\pm}{ 1+\varepsilon^\pm} \label{VIM_R}
\end{align}

The reflection coefficients in Eqs.~\eqref{PEC_R}-\eqref{VIM_R} share the property
\begin{equation}
r_s^\pm=-r_p^\pm,
\end{equation}
which implies $r_s^-r_s^+=r_p^-r_p^+\equiv w$. Consequently, all position-dependent terms in Eq.~\eqref{nsConstantR} and its $p$-polarised counterpart cancel, leaving a refractive-index shift that is independent of both position and polarisation.

\begin{equation}\label{nShiftGeneralConstantR}
\Delta n_s  = \Delta n_p= \Delta n =  -\frac{11g}{4d^4 \pi^2} \cos^2(\theta) \text{Li}_4(\rSq) 
\end{equation}
where we have abbreviated $\rSq = r_s^- r_s^+ =r_p^- r_p^+$. An immediate consequence of \eqref{nShiftGeneralConstantR} is that when the wave propagates parallel to the plates ($\theta = \pi/2$), the shift vanishes for any combination of perfect conductors (even dissimilar ones). For the more limited case of identical PECs this was noted in both Scharnhorst and Barton's early works \cite{scharnhorstPropagationLightVacuum1990,*scharnhorstCorrigendumPropagationLight2018,bartonFasterthancLightParallel1990}, the former attributing it directly to Lorentz invariance in the direction parallel to the plates. The angular dependence and polarisation independence also agree with the oblique-incidence analysis of Ref.~\cite{liberatiScharnhorstEffectOblique2001a}.

For identical PECs, $\rSq=1$ and we use $\text{Li}_4(1) = \pi^4/90$ to find:
\begin{equation}\label{scharnhorstOriginalNatural}
\Delta n  = -\frac{11\cos^2 \theta g\pi^2 }{360d^4 } 
\end{equation}
in agreement with \cite{cougo-pintoSpeedLightConfined1999,liberatiScharnhorstEffectOblique2001a} which --- for normal incidence $\theta = 0$ and explicit substitution of $g$ --- is the original Scharnhorst result \cite{scharnhorstPropagationLightVacuum1990,scharnhorstCorrigendumPropagationLight2018,bartonFasterthancLightParallel1990}; 
\begin{equation}\label{scharnhorstOriginal}
\Delta n_\text{Sch} = -\frac{11\alpha^2 \pi^2 }{8100 m^4 d^4 } ,
\end{equation}
We use the magnitude of this result as a reference scale throughout the remainder of this work. The negative sign corresponds to a phase velocity greater than $c$ within the low-frequency approximation. Restoring SI units gives
\begin{equation}
\Delta n^\text{SI}_\text{Sch} = -\frac{\hbar^4}{c^4} \frac{11\alpha^2 \pi^2 }{8100 m^4 d^4 }  \simeq - \frac{1.6 \times 10^{-32} \SI{}{\micro\meter}^4}{d^4}
\end{equation}
implying a relative velocity enhancement of around one part in $10^{32}$ for plates spaced a mere \SI{1}{\micro\meter} apart. 

For non-identical perfect conductors, $w=-1$ and we use $\text{Li}_4(-1) = -7\pi^4/720$ to find:
\begin{equation}
\Delta n = \frac{11g\cos^2 \theta}{4d^4 \pi^2}\frac{7\pi^4}{720}= \frac{77\pi^2 g\cos^2\theta}{2880d^4}
\end{equation}
which differs from the identical conductor case by a factor $-7/8$, in agreement with \cite{cougo-pintoSpeedLightConfined1999}. The appearance of this factor is not surprising --- the same ratio appears in Casimir forces between identical and dissimilar perfectly reflecting plates \cite{boyerVanWaalsForces1974,rodeCasimirEffectPerfect2018}. Notably, since the refractive index shift is positive, the wave will travel \emph{slower} than $c$. 

\begin{figure}
\includegraphics[width = \columnwidth]{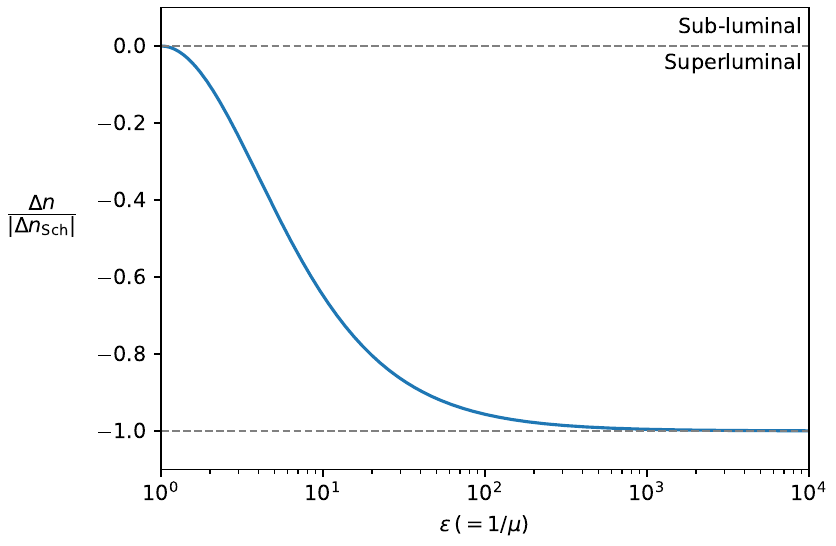}
\caption{Refractive index shift for propagation between vacuum index-matched plates in their normal direction, normalised to the magnitude of the original Scharnhorst result \eqref{scharnhorstOriginal}, which appears as the horizontal line at $-1$.}\label{indexMatchedPlot}
\end{figure}

We now turn our attention to the vacuum index-matched case described by reflection coefficients \eqref{VIM_R}, for which $r_s^\pm =- r_p^\pm$ and $r_s^- r_s^+ =r_p^- r_p^+$ remain true, but now $\rSq =  \frac{(1-\varepsilon^+)(1-\varepsilon^-)}{( 1+\varepsilon^+)( 1+\varepsilon^-)}$
\begin{equation}
\Delta n =  -\frac{11g}{4d^4 \pi^2} \cos^2(\theta) \text{Li}_4\left[\frac{(1-\varepsilon^+)(1-\varepsilon^-)}{( 1+\varepsilon^+)( 1+\varepsilon^-)}\right]
\end{equation}
which is shown for perpendicular propagation ($\theta = 0$) in Fig.~\ref{indexMatchedPlot}
for the case $\varepsilon^+ = \varepsilon^-$. The non-zero value of this shift is interesting to consider --- a material which, by definition, makes no difference to the velocity of light incident upon it, ends up changing the velocity of light outside by an impedance mismatch at its boundary affecting vacuum fluctuations.

Finally, we note that for a single plate at $z=0$, $r_\sigma^+ = 0$ and $r_s^- =- r_p^-$ remain true if the plates are perfectly reflecting or all the plates are index-matched to vacuum. This gives $\Delta n =0$ for both polarisations for all classes of media considered in this section. Perhaps surprisingly, the next section shows that this vanishing of the shift does not carry over into the case where the dependence of the reflection coefficients upon the angular variable $\ang$ is non-trivial. 

\subsection{Single non-dispersive magnetodielectric plate}

Results for a single non-dispersive plate are obtained by setting $R_\sigma^+(\var,\ang)=0$ and noting that, in the non-dispersive limit, $\varepsilon$ and $\mu$ are no longer functions of $\xi$, meaning they are no longer functions of $\var$ either. Thus we can simplify the remaining reflection coefficients to:
\begin{align}
R_s^-(\var,\ang)&=
\frac{\mu-q}
     {\mu+q} \equiv R_s(\ang),\label{singleNonDispRS}\\
R_p^-(\var,\ang)&=
\frac{\varepsilon - q}
     {\varepsilon + q} \equiv R_p(\ang) \label{singleNonDispRP}
\end{align}
with 
\begin{equation}
q=\sqrt{\cos^2\ang+
\varepsilon\mu \sin^2\ang}
\end{equation}
and $\varepsilon=\varepsilon^-$ and $\mu=\mu^-$. Using $R_\sigma^+(\var,\ang)=0$ and Eqs \eqref{singleNonDispRS} and \eqref{singleNonDispRP} in \eqref{generalFDef}, one finds $F_\sigma^\pm = R_\sigma(\ang) e^{-2 \var z}$, which causes the $\var$ integral to become trivial, giving
\begin{align}\label{ECorrSinglePlate}
&\mathcal{E} =\frac{3}{64\pi^2z^4}  \int_0^{\pi/2} \!\!\!\!\!\!\!\! \mathrm{d} \ang \,{\cos\ang}{} \notag \\
&\!\!\!\!\!\times\bigg\{ \!\!\left[R_p(\ang) - \sin^2\ang\,R_s(\ang)\right]\mParallel +2 \cos^2\ang\,R_p(\ang)\mPerp\bigg\},
\end{align}
with $\mathcal{B}$ being obtained from this by swapping $s \leftrightarrow p$. These can be substituted into \eqref{indexShiftViaCorrelatorTE} and \eqref{indexShiftViaCorrelatorTM}, yielding for both polarisations:
\begin{align}\label{nonDispersiveSinglePlateShift}
\Delta n_\sigma &= \frac{3g}{256\pi^2 z^4} \int_0^{\pi/2} d \ang\cos \ang \bigg[ 11(5-\cos 2\theta)S \cos^2 \psi  \notag \\
&+ 3 \beta_\sigma (1-\cos 2 \theta)(1-3 \sin^2 \ang)D \bigg]
\end{align}
with $S = R_p + R_s$, $D = R_p - R_s$, and where $\beta_s = 1$ and $\beta_p=-1$. As shown in Appendix~\ref{PositivityAppendix}, both polarisations exhibit a strictly positive refractive-index shift for any finite, positive, non-dispersive permittivity and permeability satisfying $\varepsilon\mu>1$, for all $z>0$ and $0\leq\theta\leq\pi/2$. A single magnetodielectric plate satisfying these conditions therefore slows down a wave passing near it. 

Integral \eqref{nonDispersiveSinglePlateShift} can be evaluated analytically for arbitrary non-dispersive $\varepsilon$ and $\mu$. The resulting expressions are lengthy, so we present here the comparatively compact results for nonmagnetic materials ($\mu=1$).
 \begin{widetext}
\begin{align}
\Delta n^{\mu = 1}_s =&\frac{g}{128\pi^2 z^4(\varepsilon-1)^{3/2}\sqrt{\varepsilon^2-1}} \notag \\ &\times \Biggl\{3\sqrt{\varepsilon^2-1}\,
\operatorname{arsinh}\!\sqrt{\varepsilon-1}
\Bigl[
(20\varepsilon^3-14\varepsilon^2-4\varepsilon+9)\cos(2\theta)
\nonumber-64\varepsilon^3+58\varepsilon^2+26\varepsilon-75
\Bigr]
\notag\\
&
\qquad-(\varepsilon-1) \Biggl[\sqrt{\varepsilon+1}\,
\Bigl(60\varepsilon^2-22\varepsilon+52
-(30\varepsilon+27)\sqrt{\varepsilon}\Bigr)\cos(2\theta)\notag \\
&\qquad \qquad \qquad \qquad +12\varepsilon^2\,
\operatorname{artanh}\!\frac{\sqrt{\varepsilon}-1}{\sqrt{\varepsilon+1}}\,
\Bigl[(10\varepsilon+3)\cos(2\theta)-32\varepsilon-3\Bigr] \notag
\\
&\qquad \qquad \qquad \qquad \qquad  \qquad \qquad +\sqrt{\varepsilon+1}\,
\Bigl(-192\varepsilon^2+110\varepsilon-404
+(96\varepsilon+225)\sqrt{\varepsilon}\Bigr)
\Biggr]\Biggr\}, \label{singlePlateAnalyticS}\\
\Delta n^{\mu = 1}_p =& \frac{g}{128\pi^2 z^4(\varepsilon-1)^{3/2}\sqrt{\varepsilon^2-1}}\notag \\
&\times \Biggl\{3\sqrt{\varepsilon^2-1}\,
\operatorname{arsinh}\!\sqrt{\varepsilon-1}\Bigl[
(2\varepsilon^3-8\varepsilon^2-7\varepsilon+24)\cos(2\theta)-46\varepsilon^3+52\varepsilon^2+29\varepsilon-90
\Bigr]\notag \\
&\qquad-(\varepsilon-1)\Biggl[\sqrt{\varepsilon+1}\,
\Bigl(6\varepsilon^2-22\varepsilon+124
-(3\varepsilon+72)\sqrt{\varepsilon}\Bigr)\cos(2\theta)
\nonumber\\
&\qquad \qquad \qquad \qquad +12\varepsilon^2\,
\operatorname{artanh}\!\frac{\sqrt{\varepsilon}-1}{\sqrt{\varepsilon+1}}\,
\Bigl[(\varepsilon-3)\cos(2\theta)-23\varepsilon+3\Bigr]
\nonumber\\
&\qquad \qquad \qquad \qquad \qquad \qquad  \qquad +\sqrt{\varepsilon+1}\,
\Bigl(-138\varepsilon^2+110\varepsilon-476
+(69\varepsilon+270)\sqrt{\varepsilon}\Bigr)
\Biggr]\Biggr\}. \label{singlePlateAnalyticP}
\end{align}
 \end{widetext}
 
\begin{figure}[h!]
\includegraphics[width = \columnwidth]{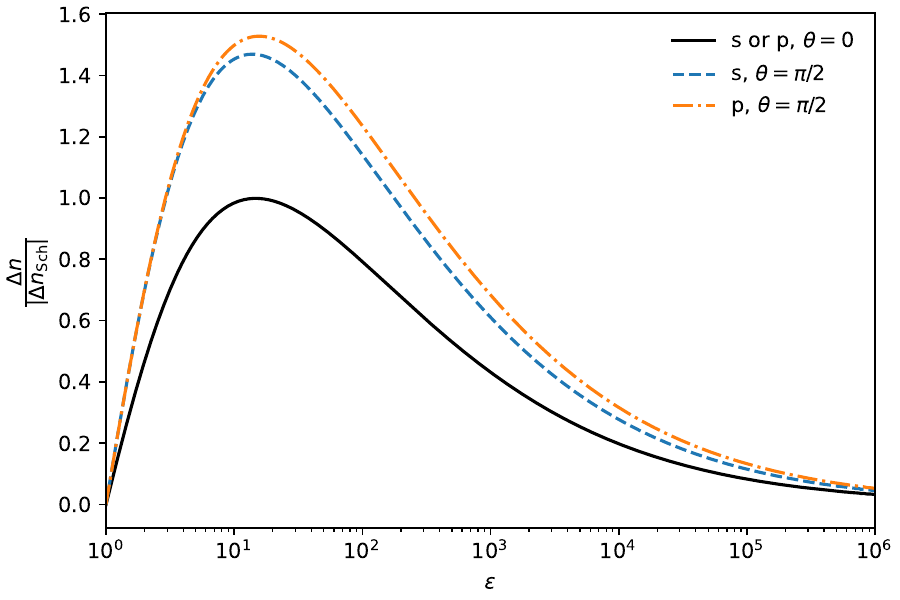}
\caption{Refractive index shifts for propagation parallel or perpendicular to an imperfectly reflecting non-magnetic plate, normalised to the magnitude of the original Scharnhorst result \eqref{scharnhorstOriginal} with $z = d/2$.}\label{singlePlateEpsPlot}
\end{figure}

\begin{figure}[h!]
\includegraphics[width = \columnwidth]{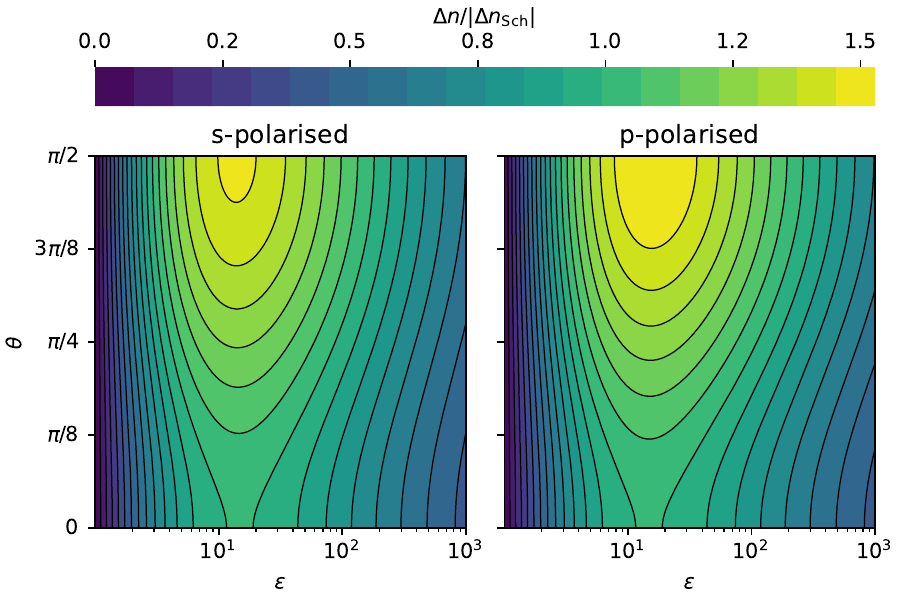}
\caption{Refractive index shifts at oblique incidence relative  to an imperfectly reflecting non-magnetic plate, normalised to the magnitude of the original Scharnhorst result \eqref{scharnhorstOriginal} with $z = d/2$.}\label{SinglePlatesAndpPolarised}
\end{figure}

Both expressions vanish in the limits $\varepsilon\to1$ and $\varepsilon\to\infty$, corresponding respectively to the absence of an interface and to a perfect electric conductor (the latter being in agreement with Sec.~\ref{constReflSection}). At intermediate permittivities, the shift exhibits a maximum, as illustrated in Fig.~\ref{singlePlateEpsPlot} (note that throughout this subsection, we normalise the shift at a distance $z$ from the interface to the magnitude of the original Scharnhorst result for two perfectly conducting plates separated by $d=2z$ --- this compares configurations with the same distance to the nearest interface).
Since the distance dependence enters entirely through the prefactor $z^{-4}$, the permittivity at which this maximum occurs is independent of the distance from the plate. Differentiating Eqs. \eqref{singlePlateAnalyticS} and \eqref{singlePlateAnalyticP} with respect to $\varepsilon$ and determining the roots numerically gives

\begin{align}
\varepsilon_{s,\text{max}} &= \varepsilon_{p,\text{max}} \approx 14.71  \text{ at } \theta = 0\\
\varepsilon_{s,\text{max}} &\approx 13.83  \text{ at } \theta = \pi/2 \\
\varepsilon_{p,\text{max}} &\approx 15.66 \text{ at } \theta = \pi/2
\end{align}
At normal incidence ($\theta = 0$), rotational symmetry ensures that the two polarisations are degenerate. Perhaps coincidentally, the magnitude of the maximum value of the shift  for normal incidence at a single plate is almost exactly the same as that for the parallel perfect reflectors originally discussed by Scharnhorst, differing by approximately 0.12\%. Figure \ref{SinglePlatesAndpPolarised}
shows the angular dependence of the shift for each polarisation, with the curves in Fig.~\ref{singlePlateEpsPlot} corresponding to the limiting cases $\theta=0$ and $\theta=\pi/2$.

\begin{figure}[h!]
\includegraphics[width = \columnwidth]{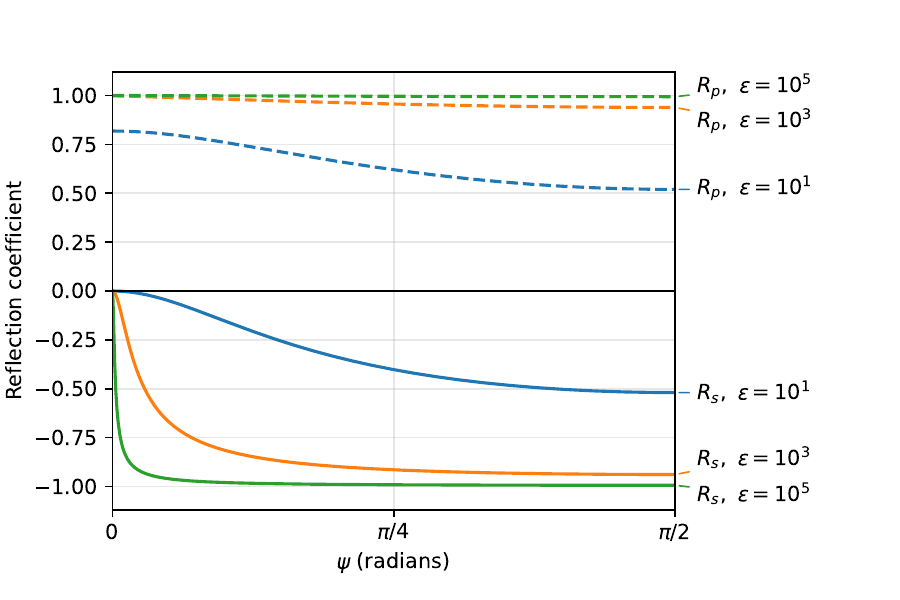}
\caption{$s$ and $p$ polarised reflection coefficients for $\mu \to 1$ and various $\varepsilon$, as a function of $\ang$ as defined just above Eq.~\eqref{generalECorr}.}\label{separateRPlot}
\end{figure}

Non-dispersive plates increasing the value of the shift (from zero) can be understood in the following way. Taking normal incidence ($\theta = 0$) in Eq.~\eqref{nonDispersiveSinglePlateShift} gives:
\begin{align}
\Delta n_\perp &= \frac{33g}{64\pi^2 z^4} \int_0^{\pi/2} d \ang  \cos^3 \psi \left[ R_p(\ang) + R_s(\ang) \right] 
\end{align}
For perfect reflectors (reflection coefficients given by \eqref{PEC_R} and \eqref{PMC_R}) the cancellation mechanism is now clear as the $s$ and $p$ reflection coefficients are minus each other. For the more general case of frequency-dependent reflection coefficients the cancellation does not necessarily happen for all frequencies and wave vectors  (of the fluctuating fields, not the `test' field undergoing a Scharnhorst effect). This is shown in Fig.~\ref{separateRPlot}, where we have plotted the $s$ and $p$ reflection coefficients \eqref{singleNonDispRS} and \eqref{singleNonDispRP} for $\mu \to 1$ and various $\varepsilon$ as a function of the variable $\ang$ defined just above Eq.~\eqref{generalECorr}. 
Thus, the perhaps surprising result that an imperfectly reflecting surface can have a greater effect on the refractive index than a perfectly reflecting one can be understood in terms of the cancellation between contributions from the two polarisations of the fluctuating electromagnetic field. For a perfect reflector this cancellation is exact, whereas for a general material interface it need no longer occur.

\subsection{Non-dispersive cavity}\label{nonDispCavitySection}

We now add the second plate back in, but retain the assumption of $\varepsilon^\pm$ and $\mu^\pm$ having no frequency-dependence. The non-dispersive limits of reflection coefficients \eqref{generalRs} and \eqref{generalRp} are given by:

\begin{align}\label{nonDispParallelR}
R_s^\pm(\ang)&=
\frac{\mu^\pm-q_\pm}
     {\mu^\pm+q_\pm}, &
R_p^\pm(\ang)&=
\frac{\varepsilon^\pm -  q_\pm}
     {\varepsilon^\pm+q_\pm}
\end{align}
where
\begin{equation}
q_\pm=
\sqrt{\cos^2\ang+
\varepsilon^\pm\mu^\pm \sin^2\ang}. 
\end{equation} 
Substituting these reflection coefficients into \eqref{generalECorr} and \eqref{generalBCorr} results in integrals where the integration over $\var$ can be performed analytically as in Sec.~\ref{constReflSection}, but the remaining angular integrals do not appear to admit closed-form evaluation. We therefore proceed numerically, evaluating the shifts \eqref{indexShiftViaCorrelatorTE} and \eqref{indexShiftViaCorrelatorTM} using the correlation functions \eqref{generalECorr} and \eqref{generalBCorr} and reflection coefficients \eqref{nonDispParallelR}.

\begin{figure}
\includegraphics[width = \columnwidth]{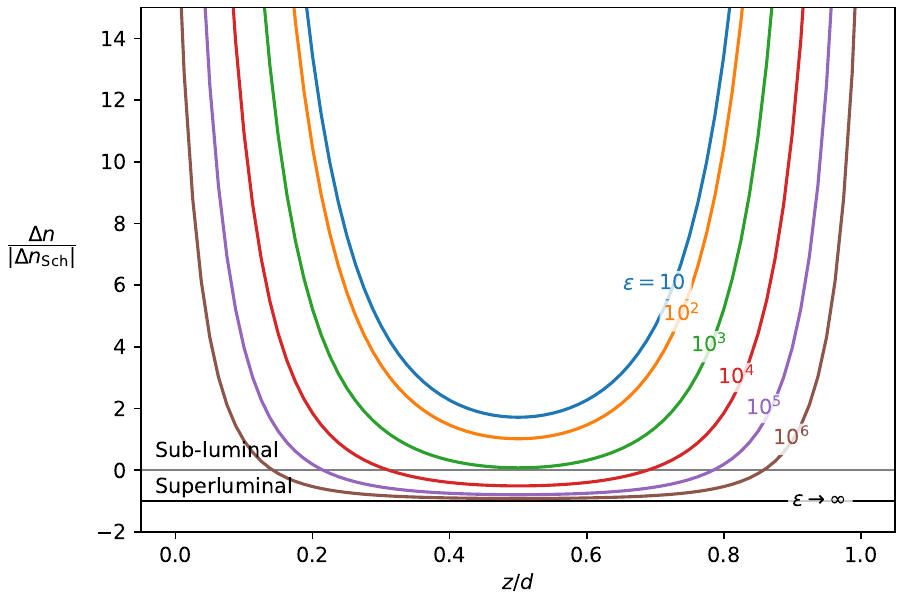}
\caption{Refractive index shifts at normal incidence (meaning $s$ and $p$ are identical) between identical non-magnetic ($\mu = 1$) non-dispersive parallel plates of various permittivities, normalised to the magnitude of the original Scharnhorst result \eqref{scharnhorstOriginal}. }\label{perpPlotParallelPlates}
\end{figure}

\begin{figure}
\includegraphics[width = \columnwidth]{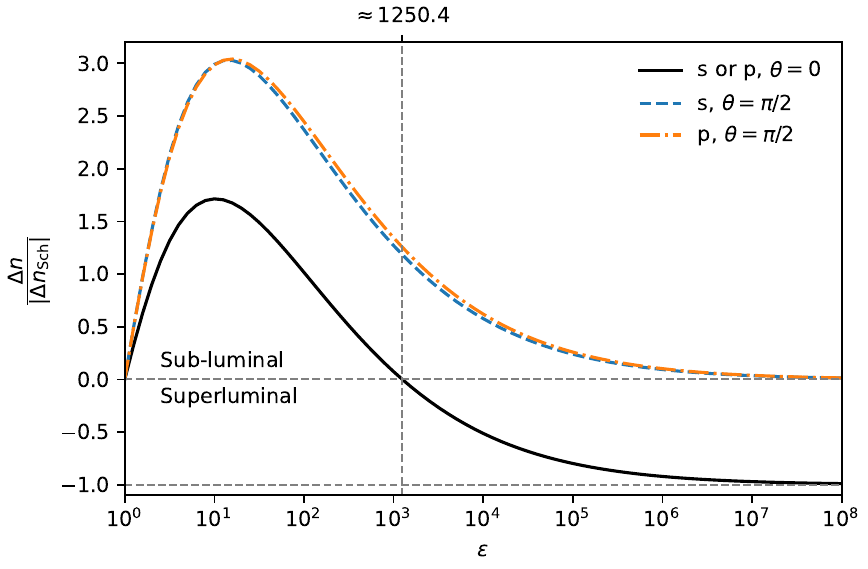}
\caption{Refractive index shifts at the midpoint between identical non-magnetic ($\mu = 1$) non-dispersive parallel plates, normalised to the magnitude of the original Scharnhorst result \eqref{scharnhorstOriginal}.  }\label{parallelPlatesEpsPlot}
\end{figure}

Results for the refractive index shift between identical ($\varepsilon^+ = \varepsilon^- = \varepsilon$), non-magnetic ($\mu^\pm \to 1$) plates are shown as a function of position in Fig. \ref{perpPlotParallelPlates} and as a function of permittivity in Fig.~\ref{parallelPlatesEpsPlot}. Both of these plots show that there is a minimum permittivity required to get \emph{any} Scharnhorst (rather than anti-Scharnhorst) effect at all. 
Numerical quadrature reveals that this transition takes place at $\varepsilon \approx 1250.4$, as indicated by the vertical dashed line on Fig.~\ref{parallelPlatesEpsPlot} --- this is another universal result that restricts even in principle the prediction of any velocity increase between identical, non-magnetic, non-dispersive dielectric plates to those with \emph{at least} that permittivity. We will postpone physical discussion of this until consideration of the more realistic case of metallic plates, where a similar phenomenon appears. 

Finally, we note that as the permittivity increases even further, the result tends to the original Scharnhorst prediction \eqref{scharnhorstOriginalNatural}, as expected. Similarly to the single-plate case, the magnitude of the shift peaks at various values depending on polarisation and angle of incidence. At the cavity midpoint, these are given by
\begin{align}
\varepsilon_{s,\text{max}} &=  \varepsilon_{p,\text{max}} \approx 10.27  \text{ at } \theta = 0\\
\varepsilon_{s,\text{max}} &\approx 14.32  \text{ at } \theta = \pi/2 \\
\varepsilon_{p,\text{max}} &\approx 15.48 \text{ at } \theta = \pi/2
\end{align}

\subsection{Metallic plates}

We now study the effect between metallic plates, modelled by unit relative permeability $\mu^\pm(\omega) = 1$ and each with the following Drude permittivity
\begin{equation}\label{drudePermittivity}
\varepsilon^\pm(\omega) =1-\frac{\omega_p^2}{\omega (\omega+i\gamma)}
\end{equation}
where $\omega_p$ is the plasma frequency and $\gamma$ is the damping parameter. Calculation of the Scharnhorst effect for such a system is closely related to the calculation in \cite{sopovaElectromagneticFieldStress2005}, where the stress-energy tensor $T$ is calculated between half-spaces with permittivity \eqref{drudePermittivity} in the limit $\gamma \to 0$ (but not explicitly related to the Scharnhorst effect). To make contact with Ref.~\cite{sopovaElectromagneticFieldStress2005} we take our Eqs.~\eqref{indexShiftViaCorrelatorTE} and \eqref{indexShiftViaCorrelatorTM} for normal incidence ($\theta = 0$) for which they become identical, and then take advantage of rotational invariance around the $z$ axis to let $\mathcal{E}_{yy} \to \mathcal{E}_{xx}$ and $\mathcal{B}_{yy} \to \mathcal{B}_{xx}$, resulting in
\begin{equation}
\Delta n_\perp = 11 g(\mathcal{E}_{xx} + \mathcal{B}_{xx}) = \frac{11g}{2} (\langle {T_{00}} \rangle + \langle {T_{zz}} \rangle)
\end{equation}
where we have additionally identified the corresponding stress-energy components. This is $11g/2$ multiplied by Eq.~(25) in \cite{sopovaElectromagneticFieldStress2005}, for the special case of no damping. Here we extend this calculation to include dissipation and investigate its consequences for the Scharnhorst effect at normal incidence. 

Substituting the permittivity \eqref{drudePermittivity} into reflection coefficients \eqref{generalRs} and \eqref{generalRp}, and inserting the resulting coefficients into the correlation functions \eqref{generalECorr} and \eqref{generalBCorr}, one finds a set of integrals that cannot be carried out analytically, so again we proceed directly to numerics. 

\begin{figure}[h!]
\includegraphics[width = \columnwidth]{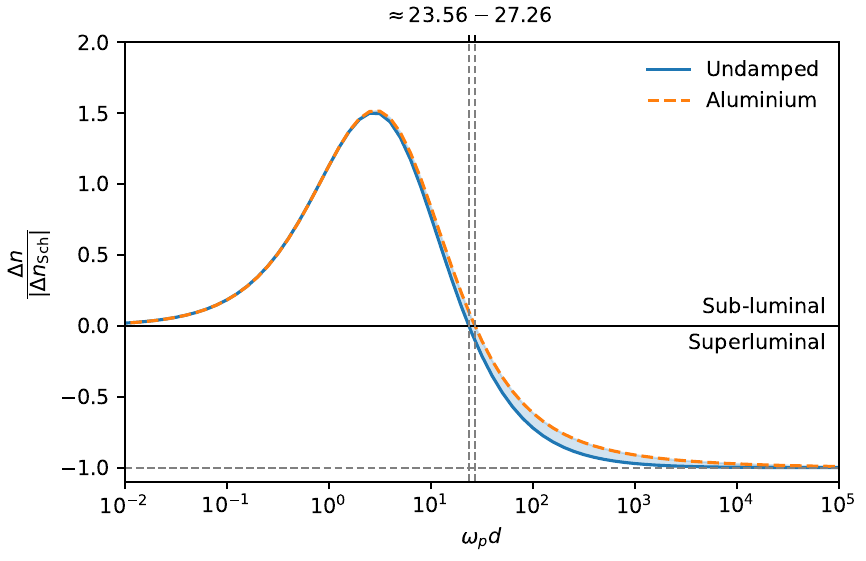}
\caption{
Refractive index shifts at normal incidence at the midpoint between identical metals as a function of $\omega_p d$ for the undamped plasma ($\gamma = 0 $) and aluminium ($\gamma = 0.082$eV, $\omega_p = 14.75$eV \cite{ordalOpticalPropertiesFourteen1985}), normalised to the magnitude of the original Scharnhorst result \eqref{scharnhorstOriginal}. Other less strongly damped metals (including K, Na \cite{blaberReviewOpticalProperties2010}, Li \cite{chingBandStructureCohesive1974}, Au and Cu \cite{ordalOpticalPropertiesFourteen1985}) fall within the shaded region between the two curves.}\label{dampedPlasma1D}
\end{figure}

Figure \ref{dampedPlasma1D} shows how the refractive index shift for normal incidence varies with the product $\omega_p d$ \footnote{This is dimensionless in natural units, the equivalent quantity in SI units is $\omega_p d/c$} for $\gamma d = 0 $ and for $\gamma = 0.082$eV (that for aluminium \cite{ordalOpticalPropertiesFourteen1985}) demonstrating that for metals (in common with non-dispersive media) the shift may be of either sign. Negative refractive index shifts (like that in the original Scharnhorst calculation) only appear for $\omega_p d \gtrsim 23.56$ for the undamped case. This fact warrants further emphasis --- for metallic surfaces there is a limit \emph{even in principle} on the combinations of (identical, local) metals and plate spacings that permit a prediction of superluminal phase velocity. 
The combinations of metals and spacings that could in principle induce a Scharnhorst effect are summarised in Table \ref{plasmaTable}, where we indicate plasma frequencies for several elemental metals, and the resulting constraints implied by Fig.~\ref{dampedPlasma1D} for the prediction of a Scharnhorst effect. 

\begin{table}[htbp]
  \centering
  \begin{tabular}{@{} ccccc @{}}
    \toprule
    Material & $\omega_p$(eV)& $\gamma$(eV)& Zero crossing & $d_\text{min}(\mu m)$ \\ 
    \midrule
    K & 4.27 & 0.013& 25.76 & 1.19 \\ 
    Na & 6.04 & 0.02 & 25.93 & 0.84 \\ 
    Li & 8.06&0.0041 & 24.04 & 0.59 \\ 
    Au & 9.03&0.026 & 25.71 & 0.56\\ 
    Cu & 7.39& 0.009 & 24.57 & 0.66 \\ 
    Al & 14.75& 0.082 & 27.25 & 0.36 \\ 
    \bottomrule
  \end{tabular}
  \caption{Plasma frequencies, damping rates, calculated zero crossings (see Fig.~\ref{dampedPlasma1D}) and the implied minimum separation required to predict any superluminal velocity at all. }
  \label{plasmaTable}
\end{table}

\begin{figure}
\includegraphics[width = \columnwidth]{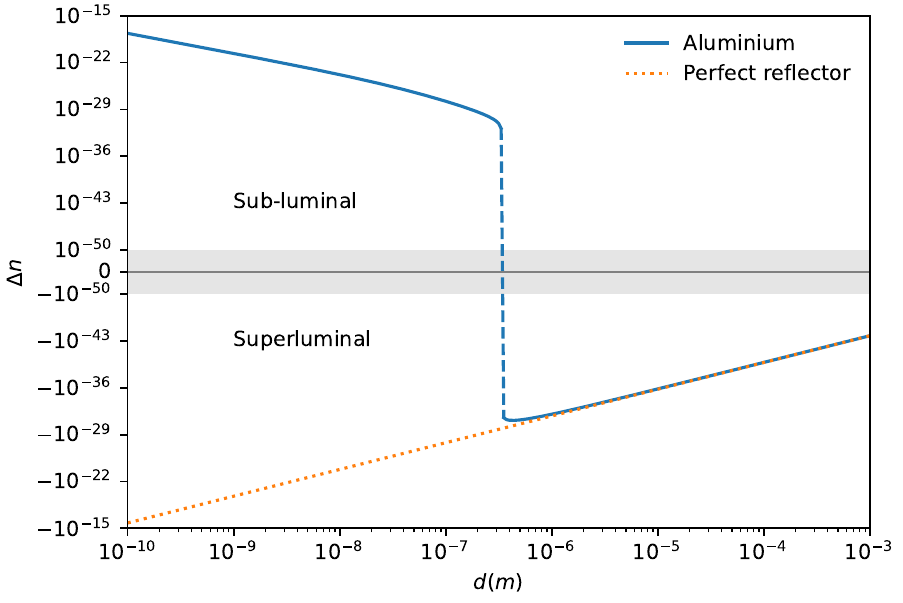}
\caption{Alternative representation of the aluminium data from Fig.~\ref{dampedPlasma1D}, converted to SI units and with the normalisation to the original Scharnhorst result removed. The scale is logarithmic, aside from the grey shaded region around zero where it is linear. The zero crossing is seen to be at $d = 0.36\mu$m, as indicated in Table~\ref{plasmaTable}. Shown for reference is the original Scharnhorst result for perfect reflectors.}\label{SIPlasma}
\end{figure}

More practically, Fig.~\ref{dampedPlasma1D} and Table \ref{plasmaTable} show that reducing the spacing between the plates is not necessarily a route towards increasing the magnitude of the effect. As $d$ is reduced, at some point the product $\omega_p d$ ($\omega_p d/c$ in SI units) will approach 23.56 (in the undamped case) and the magnitude of the negative refractive index shift will significantly decrease, before switching sign and entering the subluminal regime of positive shift in the refractive index --- not the Scharnhorst effect at all.

\subsection{Drude-Lorentz parallel plates}

Finally, we consider identical plates with unit relative permeability $\mu^\pm(\omega) = 1$ but each with the following single-resonance Drude-Lorentz permittivity:
\begin{equation}\label{drudeLorentzEps}
\varepsilon^\pm(\omega) = \varepsilon_\infty-\frac{\omega_p^2}{\omega^2 - \omega_T^2 + i \gamma \omega}
\end{equation}
where $\omega_T$ is the resonance frequency, $\varepsilon_\infty$ represents the contribution of a background polarisation and all other symbols have the same meaning as in Eq.~\eqref{drudePermittivity}. 

\begin{figure}
\includegraphics[width = \columnwidth]{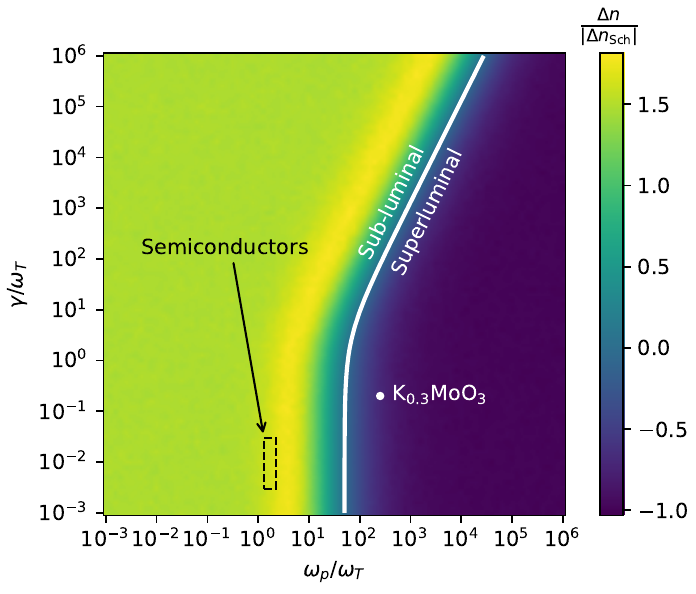}
\caption{Refractive index shift for normal incidence at the midpoint between two plates described by Eq.~\eqref{drudeLorentzEps} with $\varepsilon_\infty = 4$ (typical for semiconductors, see main text) and $\omega_T d = 1$, normalised to the magnitude of the original Scharnhorst result \eqref{scharnhorstOriginal}, as a function of scaled plasma frequency $\omega_p/\omega_T$ and scaled damping parameter $\gamma/\omega_T$. The dashed box indicates a range of parameters for typical semiconductors, and the point denotes a specific material $\mathrm{K}_{0.3}\mathrm{MoO}_3$ \cite{degiorgiCompleteExcitationSpectrum1991} with an extreme $\omega_p/\omega_T$ of $253$ and $\gamma/\omega_T = 0.2$}\label{varyGammaAndPPlot}
\end{figure}

\begin{figure}
\includegraphics[width = \columnwidth]{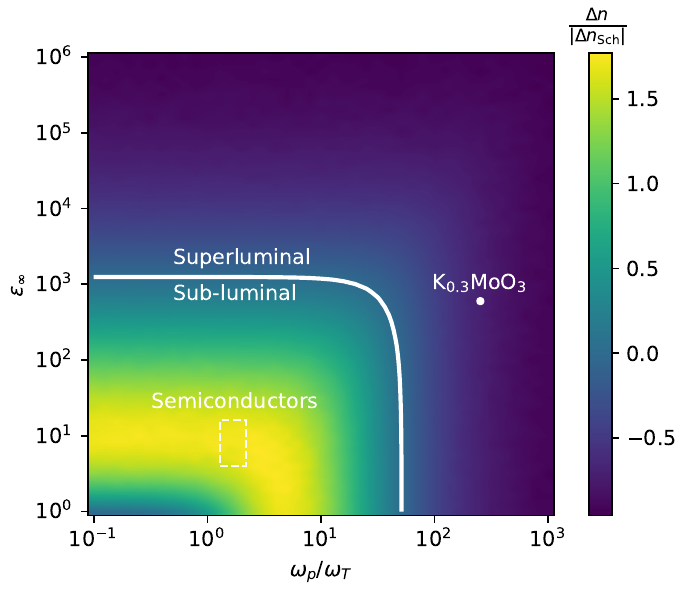}
\caption{ Refractive index shift for normal incidence at the midpoint between two plates described by Eq.~\eqref{drudeLorentzEps} with $\gamma = 0$ and $\omega_T d = 1$, normalised to the magnitude of the original Scharnhorst result \eqref{scharnhorstOriginal}, as a function of scaled plasma frequency $\omega_p/\omega_T$ and background permittivity $\varepsilon_\infty$. The dashed box indicates a range of parameters for typical semiconductors, and the point denotes a specific material $\mathrm{K}_{0.3}\mathrm{MoO}_3$ \cite{degiorgiCompleteExcitationSpectrum1991}  with $\varepsilon_\infty \approx 600$. The horizontal asymptote agrees with the critical permittivity found in section \ref{nonDispCavitySection}, as it should do.}\label{varyEpsAndPPlot}
\end{figure}

Numerical results for the refractive index shift as a function of plasma frequency and damping rate are shown in Fig.~\ref{varyGammaAndPPlot} and for plasma frequency and background permittivity in Fig.~\ref{varyEpsAndPPlot}.

There we have indicated regions representing typical values of common materials well-described by the single-resonance Drude-Lorentz permittivity \eqref{drudeLorentzEps}. These include widely-used semiconductors (GaAs, SiC, and InSb) in which the parameter ranges fall between $\varepsilon_\infty \approx 4-16$, $\omega_p/ \omega_T \approx 1.3-2.2$ and $\gamma/ \omega_T \approx 0.003 - 0.03$ (see, e.g., \cite{foteinopoulouPhononpolaritonicsEnablingPowerful2019}) --- well into the sub-luminal range. In order to support a prediction of superluminal velocity, more exotic materials with extreme parameters are required. One of these is `blue bronze' $\mathrm{K}_{0.3}\mathrm{MoO}_3$ \cite{degiorgiCompleteExcitationSpectrum1991}, indicated as a dot in Figs.~\ref{varyGammaAndPPlot} and \ref{varyEpsAndPPlot}. This example illustrates that experimentally observed oscillator parameters can support a negative refractive index shift within the present model, although a quantitative treatment of this particular material would additionally require its anisotropic optical response.

\section{Conclusion}

In this work we have developed a general formulation of the Scharnhorst effect in terms of the electromagnetic dyadic Green’s tensor, allowing for arbitrary geometries and material response functions. Applying this to planar systems, we have reproduced the known results for perfect electric and magnetic conductors at arbitrary angles of incidence, before extending the calculation to imperfectly reflecting, dispersive and dissipative media.

One perhaps counter-intuitive consequence of imperfect reflection is that it can increase the magnitude of the refractive index shift. An example of this is provided by a single plate, for which the shift vanishes in the limit of perfect reflection but is generally non-zero for imperfect reflectors. This behaviour can be understood in terms of a cancellation between contributions from the two polarisations of the fluctuating electromagnetic field, which is exact for perfect reflectors but in general does not survive for arbitrary material response functions. We have furthermore shown analytically that, for a single non-dispersive magnetodielectric plate with finite positive permittivity and permeability satisfying $\varepsilon\mu>1$, the resulting shift is always subluminal, regardless of the polarisation or propagation direction of the incident wave.

For two parallel plates, we have found that both the sign and magnitude of the refractive index shift depend on the material properties. In particular, for identical non-magnetic, non-dispersive plates, a relative permittivity exceeding approximately $1250.4$ is required to recover a prediction of superluminal phase velocity at normal incidence. A similar restriction arises for metallic plates described by the plasma model, where the corresponding condition on the plasma frequency $\omega_p$ and plate separation $d$ is $\omega_p d\gtrsim23.6$, becoming more stringent upon the inclusion of dissipation. Consideration of media described by a single-resonance Drude–Lorentz permittivity reveals further constraints on the combinations of oscillator strength, resonance frequency and damping rate capable of supporting a negative refractive index shift.

An important consequence of these results is the dependence of the Scharnhorst effect on plate separation. The $d^{-4}$ dependence of Scharnhorst's original result suggests that the magnitude of the predicted velocity increase can be enhanced simply by bringing the plates closer together (up to the restrictions imposed by modelling the plates as macroscopic objects). For metallic plates, however, we find that reducing the separation eventually suppresses the velocity increase, before reversing its sign altogether. Thus, even within the range of applicability of low-frequency effective QED with macroscopic objects, the perfect-reflector approximation can lead to qualitatively incorrect predictions for the propagation of light between material boundaries.

Throughout this work we have remained in low-frequency QED, from which no conclusions concerning the propagation velocity of a signal front can be made. Much of the discussion surrounding the Scharnhorst effect has centred on the implications of a predicted superluminal phase velocity for causality. Our results demonstrate that, quite independently of these considerations, the prediction of such a phase velocity in the first place is subject to significant restrictions imposed by the electromagnetic response of the surrounding materials.

Finally, although the explicit calculations presented here have been restricted to planar geometries, the formulation in terms of the electromagnetic Green’s tensor is more general. It would be interesting to investigate whether the restrictions identified here remain in non-planar geometries, and to what extent the additional freedoms made available by geometry and material anisotropy can be exploited to modify the Scharnhorst effect.

 \appendix

\section{Proof of positivity of the refractive-index shift near a single magnetodielectric plate}\label{PositivityAppendix}

Taking Eq.~\eqref{nonDispersiveSinglePlateShift} and changing variables to $t = \sin \ang$ we have
\begin{align}\label{positivityStart}
\Delta n_\sigma = \frac{3g}{256\pi^2 z^4} &\int_0^1 dt \bigg[ (55-11 \cos(2 \theta))(1-t^2) S \notag \\
&+ 3 \beta_\sigma (1-\cos(2\theta))(1-3t^2)D \bigg]
\end{align}
with
\begin{align}
S &= R_p + R_s =  \frac{2(\varepsilon \mu -1)(1-t^2)}{(\mu + q)(\varepsilon + q) } \label{SFactor} \\ 
D &= R_p-R_s  =\frac{2q(\varepsilon - \mu)}{(\mu + q)(\varepsilon + q) }
\end{align}
For finite $\varepsilon,\mu>0$ satisfying $\varepsilon\mu>1$, we have $q=\sqrt{1+(\varepsilon\mu-1)t^2}\geq1$ and $S>0$ for $0\leq t<1$. The first term of Eq.~\eqref{positivityStart} is therefore positive since $-1\leq\cos(2\theta)\leq1$. 

The second term of Eq.~\eqref{positivityStart} is not guaranteed to be positive, so we need to prove that it is not sufficiently negative to overwhelm the first term. Temporarily dropping the $t$-independent parts, the second integral in Eq.~\eqref{positivityStart} is:
\begin{equation}
\int_0^1 dt (1-3t^2)D = -\int_0^1 dt (1-t^2)tD'
\end{equation}
with $D' = dD/dt$, where we have integrated by parts and evaluated the boundary term which vanishes. The factor $(1-t^2)$ is positive for $0\leq t < 1$, so we require a bound on the magnitude of $tD'$, which is
\begin{align}
tD' &= t \frac{d}{dt} \left[\frac{2q(\varepsilon - \mu)}{(\mu + q)(\varepsilon + q) }\right] \notag\\
&=\frac{2(\varepsilon \mu - q^2)}{(\mu + q)(\varepsilon + q)} \frac{(\varepsilon -\mu )}{q(\mu + q)(\varepsilon + q)}t^2(\varepsilon \mu -1)
\end{align}
Now we use the fact that $2(\varepsilon \mu - q^2) = 2 (1-t^2) (\varepsilon \mu -1)$ to identify a factor of $S$ as given by Eq.~\eqref{SFactor}
\begin{align}
tD'&=S \frac{(\varepsilon -\mu )}{q(\mu + q)(\varepsilon + q)}t^2(\varepsilon \mu -1)\notag \\
&=S \frac{(\varepsilon -\mu )}{q(\mu + q)(\varepsilon + q)}(q^2-1) \label{tDPrimeResult}
\end{align}
Simple algebra shows that $|(\varepsilon - \mu)|(q^2-1) <\text{max}( \varepsilon,\mu) q^2<q(\mu + q)(\varepsilon + q)$. Thus, the numerator of \eqref{tDPrimeResult} is less than the denominator, so
\begin{equation}
|tD'|<S
\end{equation}
and therefore
\begin{align}
\left| \int_0^1 dt (1-3t^2)D \right|&= \left|-\int_0^1 dt (1-t^2)tD'\right| \notag \\
&< \int_0^1 dt (1-t^2)S 
\end{align}
where in the final inequality we are comparing to an integral of the form of the first term in \eqref{positivityStart}. This shows that, restoring the prefactors, the integral \eqref{positivityStart} is positive if:
\begin{equation}
55-11 \cos(2 \theta)>3|\beta_\sigma|(1-\cos(2\theta))
\end{equation}
which is clearly satisfied as the left hand side ranges from $44$ to $66$, while the right hand side ranges from $0$ to $6$. Thus, $\Delta n_s >0$ and $\Delta n_p>0$ for a single magnetodielectric plate. 

\bibliography{scharnhorst.bib}

@article{anisimovObservationScharnhorstEffect2026,
  title = {Observation of the {{Scharnhorst}} Effect via Multipass {{Casimir}}--{{Lloyd}} Interferometry},
  author = {Anisimov, Mikhail S. and Sinyukov, Kirill O.},
  year = 2026,
  month = apr,
  journal = {Optical and Quantum Electronics},
  volume = {58},
  number = {5},
  pages = {198},
  issn = {1572-817X},
  doi = {10.1007/s11082-026-08772-w},
  urldate = {2026-12-11},
  langid = {english}
}

@article{baroneScharnhorstEffectGeneral2005,
  title = {Scharnhorst Effect for a General Two-Parameter {{Lagrangian}} Density},
  author = {Barone, F. A. and Farina, C.},
  year = 2005,
  month = mar,
  journal = {Physical Review D},
  volume = {71},
  number = {6},
  pages = {067701},
  publisher = {American Physical Society},
  doi = {10.1103/PhysRevD.71.067701},
  urldate = {2026-07-30}
}

@article{bartonFasterthancLightParallel1990,
  title = {Faster-than-{\emph{c}} Light between Parallel Mirrors {{The Scharnhorst}} Effect Rederived},
  author = {Barton, G.},
  year = 1990,
  month = mar,
  journal = {Physics Letters B},
  volume = {237},
  number = {3},
  pages = {559--562},
  issn = {0370-2693},
  doi = {10.1016/0370-2693(90)91224-Y},
  urldate = {2026-07-30}
}

@article{bartonQEDParallelMirrors1993,
  title = {{{QED}} between Parallel Mirrors: Light Signals Faster than c, or Amplified by the Vacuum},
  shorttitle = {{{QED}} between Parallel Mirrors},
  author = {Barton, G. and Scharnhorst, K.},
  year = 1993,
  month = apr,
  journal = {Journal of Physics A: Mathematical and General},
  volume = {26},
  number = {8},
  pages = {2037},
  issn = {0305-4470},
  doi = {10.1088/0305-4470/26/8/024},
  urldate = {2026-11-03},
  langid = {english}
}

@article{beenakkerPhononScharnhorstEffect2026,
  title = {Phonon {{Scharnhorst}} Effect: {{Acoustic}} Analogue of the Vacuum-Fluctuation-Boosted Speed of Light},
  shorttitle = {Phonon {{Scharnhorst}} Effect},
  author = {Beenakker, C. W. J.},
  year = 2026,
  month = nov,
  journal = {Physical Review Research},
  issn = {2643-1564},
  doi = {10.1103/7qfx-gjd5},
  urldate = {2026-12-11},
  langid = {english}
}

@article{ben-menahemCausalityConductingPlates1990,
  title = {Causality between Conducting Plates},
  author = {{Ben-Menahem}, Shahar},
  year = 1990,
  month = nov,
  journal = {Physics Letters B},
  volume = {250},
  number = {1},
  pages = {133--138},
  issn = {0370-2693},
  doi = {10.1016/0370-2693(90)91167-A},
  urldate = {2026-07-30}
}

@article{blaberReviewOpticalProperties2010,
  title = {A Review of the Optical Properties of Alloys and Intermetallics for Plasmonics},
  author = {Blaber, M G and Arnold, M D and Ford, M J},
  year = 2010,
  month = mar,
  journal = {Journal of Physics: Condensed Matter},
  volume = {22},
  number = {14},
  pages = {143201},
  issn = {0953-8984},
  doi = {10.1088/0953-8984/22/14/143201},
  urldate = {2026-11-26},
  langid = {english}
}

@article{boyerVanWaalsForces1974,
  title = {Van Der {{Waals}} Forces and Zero-Point Energy for Dielectric and Permeable Materials},
  author = {Boyer, T. H.},
  year = 1974,
  journal = {Physical Review A},
  volume = {9},
  number = {5},
  pages = {2078--2084},
  publisher = {American Physical Society},
  issn = {0556-2791},
  doi = {10.1103/PhysRevA.9.2078},
  urldate = {2017-09-27}
}

@book{buhmann2012Book1,
  title = {Dispersion {{Forces I}} - {{Macroscopic Quantum Electrodynamics}} and Ground-State {{Casimir}}, {{Casimir-Polder}} and van Der {{Waals Forces}}},
  author = {Buhmann, S. Y.},
  year = 2012,
  volume = {247},
  publisher = {Springer},
  address = {Berlin},
  doi = {10.1007/978-3-642-32484-0},
  urldate = {2016-10-03},
  isbn = {978-3-642-32483-3}
}

@article{chingBandStructureCohesive1974,
  title = {Band Structure, Cohesive Energy, Optical Conductivity, and {{Compton}} Profile of Lithium},
  author = {Ching, W. Y. and Callaway, J.},
  year = 1974,
  month = jun,
  journal = {Physical Review B},
  volume = {9},
  number = {12},
  pages = {5115--5121},
  publisher = {American Physical Society},
  doi = {10.1103/PhysRevB.9.5115},
  urldate = {2026-11-26}
}

@article{cougo-pintoSpeedLightConfined1999,
  title = {The Speed of Light in Confined {{QED}} Vacuum: Faster or Slower than {\emph{c}}?},
  shorttitle = {The Speed of Light in Confined {{QED}} Vacuum},
  author = {{Cougo-Pinto}, M. V. and Farina, C. and Santos, F. C. and Tort, A.},
  year = 1999,
  month = jan,
  journal = {Physics Letters B},
  volume = {446},
  number = {2},
  pages = {170--174},
  issn = {0370-2693},
  doi = {10.1016/S0370-2693(98)01536-6},
  urldate = {2026-07-30}
}

@article{degiorgiCompleteExcitationSpectrum1991,
  title = {Complete Excitation Spectrum of Charge-Density Waves: {{Optical}} Experiments on {{K}} 0.3 {{MoO}} 3},
  shorttitle = {Complete Excitation Spectrum of Charge-Density Waves},
  author = {Degiorgi, L. and Alavi, B. and Mih{\'a}ly, G. and Gr{\"u}ner, G.},
  year = 1991,
  month = oct,
  journal = {Physical Review B},
  volume = {44},
  number = {15},
  pages = {7808--7819},
  issn = {0163-1829, 1095-3795},
  doi = {10.1103/PhysRevB.44.7808},
  urldate = {2026-11-26},
  copyright = {http://link.aps.org/licenses/aps-default-license},
  langid = {english}
}

@article{dittrichLightPropagationNontrivial1998,
  title = {Light Propagation in Nontrivial {{QED}} Vacua},
  author = {Dittrich, Walter and Gies, Holger},
  year = 1998,
  month = jun,
  journal = {Physical Review D},
  volume = {58},
  number = {2},
  pages = {025004},
  publisher = {American Physical Society},
  doi = {10.1103/PhysRevD.58.025004},
  urldate = {2026-11-23}
}

@article{foteinopoulouPhononpolaritonicsEnablingPowerful2019,
  title = {Phonon-Polaritonics: Enabling Powerful Capabilities for Infrared Photonics},
  shorttitle = {Phonon-Polaritonics},
  author = {Foteinopoulou, Stavroula and Devarapu, Ganga Chinna Rao and Subramania, Ganapathi S. and Krishna, Sanjay and Wasserman, Daniel},
  year = 2019,
  month = dec,
  journal = {Nanophotonics},
  volume = {8},
  number = {12},
  pages = {2129--2175},
  publisher = {De Gruyter},
  issn = {2192-8614},
  doi = {10.1515/nanoph-2019-0232},
  urldate = {2026-12-15},
  copyright = {De Gruyter expressly reserves the right to use all content for commercial text and data mining within the meaning of Section 44b of the German Copyright Act.},
  langid = {english}
}

@article{giesLightPropagationNontrivial1998,
  title = {Light Propagation in Non-Trivial {{QED}} Vacua},
  author = {Gies, Holger and Dittrich, Walter},
  year = 1998,
  month = jul,
  journal = {Physics Letters B},
  volume = {431},
  number = {3},
  pages = {420--429},
  issn = {0370-2693},
  doi = {10.1016/S0370-2693(98)00572-3},
  urldate = {2026-11-23}
}

@article{latorreSpeedLightNontrivial1995,
  title = {Speed of Light in Non-Trivial Vacua},
  author = {Latorre, Jos{\'e} I. and Pascual, Pedro and {Rolf Tarrach}},
  year = 1995,
  month = mar,
  journal = {Nuclear Physics B},
  volume = {437},
  number = {1},
  pages = {60--82},
  issn = {0550-3213},
  doi = {10.1016/0550-3213(94)00490-6},
  urldate = {2026-11-26}
}

@article{liberatiFasterthancSignalsSpecial2002,
  title = {Faster-than-c Signals, Special Relativity, and Causality},
  author = {Liberati, Stefano and Sonego, Sebastiano and Visser, Matt},
  year = 2002,
  month = may,
  journal = {Annals of Physics},
  volume = {298},
  number = {1},
  eprint = {gr-qc/0107091},
  pages = {167--185},
  issn = {00034916},
  doi = {10.1006/aphy.2002.6233},
  urldate = {2026-07-30},
  archiveprefix = {arXiv}
}

@article{liberatiScharnhorstEffectOblique2001a,
  title = {Scharnhorst Effect at Oblique Incidence},
  author = {Liberati, Stefano and Sonego, Sebastiano and Visser, Matt},
  year = 2001,
  month = mar,
  journal = {Physical Review D},
  volume = {63},
  number = {8},
  pages = {085003},
  publisher = {American Physical Society},
  doi = {10.1103/PhysRevD.63.085003},
  urldate = {2026-12-11}
}

@article{milonniImpossibilityMeasuringFasterthanc1990,
  title = {Impossibility of Measuring Faster-than-c Signaling by the {{Scharnhorst}} Effect},
  author = {Milonni, Peter W. and Svozil, Karl},
  year = 1990,
  month = oct,
  journal = {Physics Letters B},
  volume = {248},
  number = {3},
  pages = {437--438},
  issn = {0370-2693},
  doi = {10.1016/0370-2693(90)90317-Y},
  urldate = {2026-07-30}
}

@article{ordalOpticalPropertiesFourteen1985,
  title = {Optical Properties of Fourteen Metals in the Infrared and Far Infrared: {{Al}}, {{Co}}, {{Cu}}, {{Au}}, {{Fe}}, {{Pb}}, {{Mo}}, {{Ni}}, {{Pd}}, {{Pt}}, {{Ag}}, {{Ti}}, {{V}}, and {{W}}},
  author = {Ordal, M. A. and Bell, Robert J. and Alexander, R. W. and Long, L. L. and Querry, M. R.},
  year = 1985,
  month = dec,
  journal = {Applied Optics},
  volume = {24},
  number = {24},
  pages = {4493},
  publisher = {Optical Society of America},
  issn = {0003-6935},
  doi = {10.1364/AO.24.004493},
  urldate = {2016-02-03},
  langid = {english}
}

@article{rodeCasimirEffectPerfect2018,
  title = {Casimir Effect for Perfect Electromagnetic Conductors ({{PEMCs}}): A Sum Rule for Attractive/Repulsive Forces},
  author = {Rode, Stefan and Bennett, Robert and Buhmann, Stefan Yoshi},
  year = 2018,
  month = apr,
  journal = {New Journal of Physics},
  volume = {20},
  number = {4},
  pages = {043024},
  issn = {1367-2630},
  doi = {10.1088/1367-2630/aaaa44}
}

@article{rodriguesPhysicalMeasurableVacuum2004,
  title = {The Physical Measurable Vacuum Energy Density in Rectangular Geometries and the {{Scharnhorst}} Effect},
  author = {Rodrigues, R. B. and Svaiter, N. F.},
  year = 2004,
  month = nov,
  journal = {Physica a-Statistical Mechanics and Its Applications},
  volume = {342},
  number = {3-4},
  pages = {529--550},
  publisher = {Elsevier},
  address = {Amsterdam},
  issn = {0378-4371, 1873-2119},
  doi = {10.1016/j.physa.2004.05.083},
  urldate = {2026-07-30},
  langid = {english}
}

@article{scharnhorstCorrigendumPropagationLight2018,
  title = {Corrigendum to ``{{On}} Propagation of Light in the Vacuum between Plates'' [{{Phys}}. {{Lett}}. {{B}} 236 (1990) 354]},
  author = {Scharnhorst, K.},
  year = 2018,
  month = dec,
  journal = {Physics Letters B},
  volume = {787},
  pages = {204},
  issn = {0370-2693},
  doi = {10.1016/j.physletb.2018.12.002},
  urldate = {2026-11-23}
}

@article{scharnhorstPropagationLightVacuum1990,
  title = {On Propagation of Light in the Vacuum between Plates},
  author = {Scharnhorst, K.},
  year = 1990,
  month = feb,
  journal = {Physics Letters B},
  volume = {236},
  number = {3},
  pages = {354--359},
  issn = {0370-2693},
  doi = {10.1016/0370-2693(90)90997-K},
  urldate = {2026-11-03}
}

@article{sopovaElectromagneticFieldStress2005,
  title = {Electromagnetic Field Stress Tensor between Dielectric Half-Spaces},
  author = {Sopova, V. and Ford, L. H.},
  year = 2005,
  month = aug,
  journal = {Physical Review D},
  volume = {72},
  number = {3},
  pages = {033001},
  publisher = {American Physical Society},
  doi = {10.1103/PhysRevD.72.033001},
  urldate = {2026-12-11}
}

\end{document}